# Multiplexed fiber scanning architecture for scalable laser projection

**YIXIN HONG,[1] SAFWAN BURHANUDIN,[1] ZI JING TAN,[1] AND KAICHENG LIANG[1,*]**

*[1] School of Chemistry, Chemical Engineering and Biotechnology (CCEB), College of Engineering, Nanyang Technological University, Singapore*
** kaicheng.liang@ntu.edu.sg*

**Abstract:** Conventional pixel-array displays increase resolution by integrating more modulating elements, placing greater demands on fabrication and electronics control. Laser scanning instead forms images through coordinated beam motion and temporal light modulation. Adding scanning channels can increase image points and projection area, but typically requires separate scan actuators for each channel or large scan mirrors incorporating complex multi-beam geometries. Here we demonstrate multi-beam laser projection using an array of six scanning optical fibers in two vertically stacked layers on a single compact piezoelectric bender. Strong vibration in the major axis of the 1-dimensional bender actuator produced reliable coupled actuation in the orthogonal axis for 2-dimensional motion, producing consistent resonant spiral scanning of multiple fiber cantilevers mounted horizontally and vertically. Mapping image content onto each fiber’s measured trajectory, together with spatial scaling and alignment, enabled tiled projection without requiring identical scanning trajectories. The six-fiber projection covered an area 4.3 times the mean area of each individual scan field. We further demonstrate grayscale projection using digital (binary) laser modulation, and project a complex artwork across six scan fields. These results demonstrate scalable optical channel count for large projection coverage under shared mechanical actuation, providing a basis for highly multiplexed fiber arrays scanned with straightforward planar actuators.

## 1. Introduction

The relentless pursuit for higher image resolution within increasingly constrained physical footprints, particularly in mixed, virtual and augmented reality systems, continues to drive advances in display technology. Traditional pixel-array architectures, including light-emitting diode (LED) and liquid-crystal-on-silicon (LCoS) displays, generate images through millions of individually addressable elements. Increasing pixel density requires smaller pixels and finer fabrication tolerances, which introduce challenges such as parasitic electrical losses, fabrication-induced non-uniformity in emitter performance, and interconnection complexity when integrating large numbers of emitters [1–4]. As displays integrate more emitters, each must be placed with greater precision, leaving less tolerance for failed or misplaced chips [5]. These demands motivate architectures that decouple the number of addressable pixels from physical emitters.

Laser-based scanning systems offer a wide color gamut owing to their narrow emission linewidths, and flexible control over spatial sampling [6]. In these systems, a moving optical beam traces a sequence of sampling points, and is modulated temporally according to the desired image content. The number and distribution of sampling points are determined by the scanning trajectory, laser modulation rate and frame rate. Sampling density alone does not set resolution, which is also limited by the optical spot size and the overlap between neighboring samples. Two representative approaches to beam scanning in a compact architecture are MEMS mirrors and fiber scanners. Microelectromechanical systems (MEMS) scanners steer a laser beam in free space using resonantly driven micromirrors, with synchronized laser modulation [6,7]. In electrostatic MEMS scanners, large scan angles can require high drive voltages of about 100 V or more [8]. Electromagnetic scanners can operate at lower voltages, but external magnets used in some designs increase the scanner footprint [7]. Fiber scanners, alternatively, deliver light through an optical fiber, and the emitted beam is scanned by resonant motion of its cantilevered end [9–17]. Early work on wearable low-vision aids used bimorph piezoelectric benders to raster-scan a cantilevered fiber, projecting icons onto the retina of human test subjects [14]. Schowengerdt et al. subsequently demonstrated a full-color scanning-fiber pico-projector, 1 mm in diameter and 9 mm long, that used a piezoelectric tube actuator to display video at up to 60 Hz [16]. Delivery of light through an optical fiber allowed the projection head to be physically separated from the laser sources and driving electronics, which can be placed distally. These demonstrations showed the potential of fiber scanning for compact projection and wearable displays. More recent work has addressed the spatial characteristics of fiber-based projection, including a system designed for high resolution and improved brightness uniformity through the fiber’s scan-path design [12,18].

Scanning provides flexibility in allocating image points, but increasing spatial sampling density without a proportional increase in mechanical complexity remains a challenge in scanning optical systems [13,14,16,19]. Applications from endoscopic imaging to compact projection demand dense optical sampling with tight constraints on device size, power consumption, and actuator count [13,14,16]. In scanning display architectures that use a dedicated actuator for each optical channel, increasing channel count also requires additional actuators. Tiling or mosaicking the outputs of multiple scanner modules can increase the total number of displayed image points and the projected area, but at the cost of additional scanning elements and control requirements. For example, Lippert and Tegreene proposed tiled displays using multiple scanning mirrors [20], while Schowengerdt and Watson described two-dimensional arrays of piezoelectric tube-driven fiber scanners [21]. In both, adding image points means adding scanners, so the mechanical complexity described above persists.

Piezoelectric benders provide a platform for two-dimensional fiber scanning through one-dimensional actuation. Lissajous scanning has been demonstrated by exciting the orthogonal resonances of mechanically asymmetric fiber cantilevers with a single bender [9,10], and spiral scanning with single-mode fibers has been achieved through coupling between orthogonal motions under the same one-dimensional actuation [15,22]. Our group demonstrated multiplexed spiral and cycloid scanning with mosaicked fields of view, using a row of three fibers actuated by a single shared bender [15]. The fibers were optimized to scan synchronously along identical trajectories, enabling tiled imaging fields for optical coherence tomography, and extended optical coverage without additional actuators.

Here we introduce a multi-fiber resonant scanning laser projection architecture in which independently modulated optical channels contribute separate regions of a composite image. Single-mode optical fibers are mounted on a common one-dimensional piezoelectric bender in $1 \times 1$, $1 \times 2$ and $2 \times 3$ (rows × columns) configurations, demonstrating the multiplexing of fiber scanning channels in both horizontal and vertical directions. A microcontroller controls laser modulation, and a shared lens downstream of the fiber array projects the images formed by the scanning fiber tips. A single ramped sinusoidal drive generates two-dimensional spiral trajectories across the array, and the scan regions between adjacent fibers are designed to overlap. The scanning fibers share mechanical actuation, and image content is mapped onto each fiber’s measured trajectory. Spatial scaling and alignment methods enable multiple projection regions to be tiled into a composite image. We also demonstrate grayscale reproduction of image detail through binary dithering [23], followed by a more complex projection of an artwork tiled across six fiber scan regions. The proposed approach provides a framework for multi-channel fiber scanning systems where optical channel count can be increased without additional mechanical actuators.

## 2. Materials and Methods

### *2.1 Scanner assembly and actuation*

Building upon the fiber-scanning architecture previously reported by our group [15], single-mode optical fibers (SM600, Thorlabs) were attached on the same side of piezoelectric benders (BA3502, PiezoDrive) in 1 × 1, 1 × 2 and 2 × 3 configurations for separate prototypes. An alignment jig was used to position the fibers following resin printed glue guide templates, with fixed 0.5 mm horizontal and vertical groove spacings. Cantilever lengths defined resonant frequency [16], and were precisely measured with a micrometer screw gauge to achieve resonance near 500 Hz. Following positioning of the fibers on the bender with measured cantilever lengths, epoxy glue was applied to the fiber-aligning grooves of the glue guide and placed over the fibers at the edge of the bender. The bottom layer of three fibers was fabricated and left to cure for 24 hours before the top layer of fibers was similarly aligned to the glue guide and fixed in position with a second resin-printed part for the 2 × 3 scanner. All scanners were assembled using identical procedures under a stereomicroscope, ensuring precise alignment and repeatability. Scanners were then mounted on a benchtop set up with a machined aluminum clamp, secured using a single vertical screw (Fig. 1a,b). This simplified the two-screw clamp used in earlier work from our group, where a side screw adjusted coupling to the orthogonal axis [24]. In the present design, the bender is held within a fixed-width opening with no horizontally adjustable components. Coupling to the orthogonal axis occurs through contact between the bender and the inner walls of the opening during actuation. The vertical screw was used to tune scan circularity for two-dimensional spiral scanning of the fiber cantilever.

A single-channel sinusoidal drive signal was generated using a data acquisition card (PCIe-6353, National Instruments) controlled by custom software and amplified (TD250, PiezoDrive) to drive the piezoelectric bender at the designed frequency of 500 Hz. Amplitude modulation was applied to a constant sinusoid waveform to generate ramped drive voltage, producing 2D circular scans of progressively increasing radius (Fig. 1c). An equivalent-period decreasing amplitude ramp was employed to reduce residual oscillations of the fiber cantilever before the next scan.

### *2.2 Optical setup*

Three independent low-cost, low-power (<5 mW) red laser diode modules (HW-493, Kuriosity) were coupled into single-mode optical fibers using air-spaced doublet collimators (F810APC-635, Thorlabs). Large 5 mm diameter input beams were focused into the fiber cores. Up to three active laser sources were driven simultaneously and sequentially switched between the top and bottom layers (three fibers per layer) for the 2 × 3 scanner matrix.

The image at the scanning fiber tip array was projected across a lens (LA1805-AB-ML, Thorlabs) to form a simple free-space display system. The distance from the fibers’ tips to the lens and the subsequent distance from the lens to the target projection plane were adjusted on a dovetail optical rail to yield focused projections approximately 2 m and 5 m from the back of the lens.

### *2.3 Laser control and signal synchronization for imaging*

Red laser diode modules were modulated in a binary on/off manner up to an update rate of 2 MHz. General purpose input/output (GPIO) pins on the microcontroller (ESP32-WROOM-S3, Espressif Systems) produced the timed binary laser modulation sequence. To enable reliable operation of the laser modules, the GPIO output signal was buffered using a N-channel transistor (BSS138, Onsemi) and high-speed non-inverting gate-driver stage (IX4427, IXYS Corporation) to provide sufficient drive capability for multi-megahertz square-wave modulation of the laser modules.

The 1 × 1 scanner was operated at 1 Hz and 0.5 Hz to acquire 1,000- and 2,000-line (circle) images, respectively, with only the upramp portion of each scan. The 1 × 2 scanner was operated at 1 Hz to acquire overlapping 1,000-line scans for each fiber, and the 2 × 3 scanner was driven at 0.5 Hz to acquire 2,000-line images per fiber.

The scanner drive waveform and laser modulation sequence were generated on independent timing systems. The data acquisition card produced the scanner drive signal, while the laser sequence was controlled by a microcontroller. A digital trigger from the data acquisition card at the start of each digital ramp cycle provided a common timing reference for synchronizing the physical fiber scans with the laser modulation sequences (Fig. 2a).

To align the laser modulation sequence with the onset of physical fiber motion, the delay between the digital drive waveform and physical fiber motion was determined for each fiber. The microcontroller output delay relative to the input trigger was also measured following each data upload, accounting for variations associated with the uploaded sequence and number of active channels. The difference between the start of the microcontroller output and physical scan start was used to determine the duration of an initial OFF-point sequence inserted before the imaging sequence. This sequence was generated at the same temporal resolution as the laser modulation output (e.g., 1 µs at 1 MHz), allowing the laser modulation to be aligned with the onset of physical fiber motion.

### *2.4 Sampling considerations*

The spatial sampling density of the spiral scans was determined by the spacing between successive points in a revolution and between successive revolutions. According to the Nyquist sampling criterion, at least two sampling points per spatial period are required to reproduce the spatial information of an image [25]. To estimate the sampling intervals, an ideal circular spiral sampled at uniform temporal intervals was assumed, with circumferential sampling density decreasing as scan radius increased. The maximum spacing between successive points occurred at the outermost revolution and was estimated as $\Delta s_{\mathrm{max}} = \frac{2\pi R}{N}$, where $R$ was the maximum scan radius and $N$ was the number of points per revolution. The temporal sampling interval was given by $t_p = \frac{1}{f_s N}$, and the corresponding laser modulation rate was $f_L = f_s N$, where $f_s$ is the scanner frequency. Assuming a linear increase in scan radius, the radial spacing between successive revolutions was $\Delta r = \frac{R}{N_{rev}} = \frac{R f_{\mathrm{frame}}}{f_s}$, where $N_{rev}$ was the number of revolutions per frame and $f_{\mathrm{frame}}$ was the frame rate during active projection. For a given scanner frequency, the laser modulation rate and frame rate were used to control the circumferential and radial sampling densities, respectively. The scan dimensions and laser spot size scaled approximately proportionally with projection distance and the ratio between the spatial sampling interval and spot diameter was largely independent of projection distance.

At a projection distance of 2 m, the elliptical scan field covered an approximate area of 27.9 $cm^2$, corresponding to an equivalent circular scan radius of 29.8 mm. The mean laser spot diameter at half maximum intensity was 376.8 µm measured using a beam profiler (WinCamD-XHR, DataRay Inc.). At 2000 points per revolution, the estimated circumferential sampling interval of the equivalent circular scan was 93.6 µm, with approximately four sampling intervals per spot diameter. This sampling density required a laser modulation rate of 1 MHz and a temporal sampling interval of 1 µs. Frame rates of 1 Hz and 0.5 Hz corresponded to 500 and 1000 revolutions per frame, giving estimated radial sampling intervals of 59.6 µm and 29.8 µm, respectively. Both radial and circumferential sampling intervals were thus smaller than half the measured spot diameter under the circular scan approximation.

### *2.5 Image sampling and reconstruction of scan path*

Fiber trajectories were sampled from a position sensitive detector (PDP90A, Thorlabs) with a digital oscilloscope (TBS2204B, Tektronix) at 62.5 kS/s. The digital trigger defining the start of the digital actuation waveform and two-dimensional fiber displacement information were recorded simultaneously. The measurements were filtered using a fourth-order low-pass Butterworth filter with a cutoff frequency of 650 Hz. To estimate the onset of physical fiber motion, the filtered radial displacement was calculated from the displacement coordinates as $\sqrt{\mathrm{x}^2 + \mathrm{y}^2}$ and smoothed using a moving average spanning 5-20 sinusoid periods. The minimum of the smoothed radial displacement signal was identified as the estimated scan onset.

The filtered and reconstructed trajectories were linearly interpolated at uniform time intervals to generate a defined number of imaging points per revolution. Binary intensity (on/off) points corresponding to the input image were then mapped using the sampled trajectories (Fig. 2b). As the scan trajectory was sampled at equal time intervals, there was higher spatial point density where the fiber moved more slowly. This increased the point density near the center of the projections and produced localized overexposure. The number of active points in slow regions was reduced using a speed-dependent blanking approach to improve the spatial uniformity of active points across the scan areas. Local speed was estimated from the filtered, resampled fiber trajectory and normalized to the maximum speed along the trajectory. Points moving at or below 0.005 of the maximum speed were always set to OFF. For faster points, the probability of remaining active increased with speed. Points set to OFF remained in the sequence, preserving its length and timing relative to a constant laser modulation rate (Fig. 2c).

Input images were converted to grayscale using either intensity thresholding or Floyd–Steinberg dithering [23]. For binary thresholding, pixels with intensities above a threshold of 127 were assigned a value of 1 (ON), while the remaining pixels were assigned a value of 0 (OFF). Floyd–Steinberg dithering was applied to represent intermediate intensity levels through the spatial distribution of binary pixels. The resulting binary patterns were mapped using the reconstructed fiber trajectories to generate individual laser modulation sequences, with each sampled point assigned an ON or OFF state (Fig. 3a). The binary laser control sequences were stored in compact 8-bit digital format compatible with the ESP-IDF framework for microcontroller-based execution of transistor-transistor logic (TTL) laser modulation. Image conversion and trajectory sampling were implemented using custom code.

### *2.6 Projection and image adjustment for scan multiplexing*

The scanner was first actuated using a continuous sinusoidal drive signal without amplitude modulation to define the maximum boundary profile of each fiber at a fixed drive voltage. The mechanical clamping was adjusted to optimize scan size, circularity, and overlap between adjacent scan areas in the $1 \times 2$ and $2 \times 3$ scanners.

For multi-fiber registration, a square reference pattern containing an asymmetrical “R” was plotted along each measured spiral scan path. The pattern was configured to occupy the largest centered square that fit within each scan region and was projected through the corresponding fiber channel. The resulting projection was photographed. The digital plots of the reference pattern on measured trajectories were overlaid on the respective photographed regions and scaled and rotated to align the fields. This alignment was used to define a distinct subregion for each of the two scan areas in the $1 \times 2$ scanner and each of the six scan areas in the $2 \times 3$ scanner, within the maximum scan region specified by the digital plots. The photograph intended for projection was then divided according to these defined scan areas. Each region was transformed back to the scale and geometry of the original digital image to determine the input images’ conformation required to project the intended images at the desired scale across the overlapping fibers (Fig. 3b, c).

To visualize the tiled images produced by the six-channel scan, the projected fields of view were recorded at 240 frames per second (fps) using an iPhone 11 camera (Apple Inc.) with a 26 mm lens and an $f/1.8$ aperture. Three laser channels were captured in each of two recordings, with the active lasers switched between recordings. Maximum-intensity projections were generated from the recordings in ImageJ. Areas were measured in ImageJ after calibrating the scale bar, using the square selection tool to fit the projected images.

## 3. Results

### *3.1 Multi-fiber resonant projection*

Scanners fabricated in $1 \times 1$, $1 \times 2$ and $2 \times 3$ configurations using identical piezoelectric benders (~$50 \times 2.5$ mm, Fig. 1b) were operated near their designed resonance frequency of 500 Hz. In the $1 \times 2$ and $2 \times 3$ configurations, two and six fibers, respectively, were scanned in tandem under shared mechanical actuation. The fibers moved in parallel, generating repeatable two-dimensional scanning trajectories with overlapping scan regions. No mechanical interference between adjacent fibers was observed. The overlap allowed the projection area to be extended through spatial alignment of imaging regions by separate fibers. Variations in scan amplitude and trajectory were observed between fibers mounted on a common bender, resulting in differences in the shape, orientation and size of their respective elliptical scan regions. Similar variations were observed in both the two-fiber (Fig. 4c) and six-fiber (Fig. 5a) configurations. These variations may reflect differences in mechanical damping, coupling of the actuation drive to each fiber, and fabrication tolerances, although their individual contributions were not characterized. Differences in scan trajectories were accounted for through image mapping and spatial alignment of the projection regions, producing a continuous image over the combined scanned area.

### *3.2 Temporal synchronization and physical trajectory mapping*

Initial projection experiments mapped image points onto a theoretical Archimedean spiral trajectory, assuming negligible differences between the actuation waveform and physical fiber motion, as well as negligible delays in microcontroller output relative to the start of scans. The resulting images exhibited significant rotational artifacts and geometric distortions (Fig. 4a, c). Delays between the actuation waveform and physical fiber trajectory also varied across different scanners and between fibers mounted on the same bender. Although this delay differed between fiber and scanners, it remained consistent for a given fiber within a fixed system configuration. The microcontroller output exhibited delays of 20–350 µs relative to the common digital trigger waveform, as measured using an oscilloscope. The delays depended on the length of data uploaded for streaming and the data output rate, with larger datasets and higher output rates associated with longer delays. In addition, the delay between the onset of the actuation waveform and the start of physical fiber motion was on the order of milliseconds. Consequently, microcontroller output initiated before the fibers physical scanning motion started. A sequence of OFF points was inserted at the beginning of the data output sequence, accounting for the timing difference between the microcontroller sequence start and the onset of physical fiber motion. This synchronized the laser modulation sequence with the start of the physical scan, reducing the rotational offset of the projected images. Separately, mapping image points onto the measured physical trajectories, rather than the theoretical spiral trajectories, reduced the geometric distortions observed in the initial projections (Fig. 4a).

### *3.3 Image detail and grayscale projection*

Image detail increased with the number of sampled points per revolution. A $5 \times 5$ square grid was projected using 2, 20, 200 and 2000 points per revolution, in 1000-revolution projections (Fig. 4b). The corresponding temporal intervals between projected points were 1 ms, 100 µs, 10 µs and 1 µs, respectively. At 2 points per revolution, the projected image showed little resemblance to the input grid, as each binary laser state was held for half a revolution. Increasing the sampling density to 20 points per revolution produced partially distinguishable square-like features, while 200 points per revolution yielded a more recognizable grid, although jagged structures and discontinuities remained, more noticeably along the outermost revolutions. At 2000 points per revolution, the projected grid exhibited continuous lines and filled regions with well-defined edges within the circularly scanned trajectory. Increasing the sampling rate provided finer spatial sampling along the scanning trajectory and improved projected image detail. Faster fiber motion along the outer revolutions increased sample spacing at a given sampling rate, making discontinuities more apparent in these regions. Higher sampling density therefore improved projected image detail for a constant scanning trajectory and optical spot size. Both of which were separate constraints on achievable spatial resolution.

The effect of speed-dependent blanking on projection intensity uniformity was demonstrated using an image of a Chrome Dinosaur (Fig. 2d). With uniform temporal sampling, a prominent bright artifact was observed near the center of the projected image, corresponding to the higher density of projection points in the regions of lower scan speed (Fig. 2c). Speed-dependent blanking reduced the concentration of active points in these regions through binary ON/OFF control while retaining a constant laser modulation update rate. This visually reduced the central bright artifact and produced a more uniform intensity distribution across the projected image.

To evaluate the effect of speed-dependent blanking on projection resolution, a USAF-1951 target was projected at 5 m with 2000 points per revolution over 1000 revolutions (Fig. 4d). The projection with uniform temporal sampling had a greater number of active points and exhibited finer distinguishable features in both horizontal and vertical line orientations. In comparison, speed-dependent blanking reduced the number active points, particularly in the central regions with lower scanning speed, resulting in poorer distinguishable line features in the captured projection. Resolution was assessed from the corresponding horizontal and vertical intensity profiles using Sparrow’s criterion (Fig. 4d). These indicate a trade-off between improved intensity uniformity and projection resolution with the current method.

The 5 m projection distance facilitated capturing finer spatial features of the USAF-1951 target using the camera. The image projected at a further distance occupied a larger area, while preserving the relative dimensions of the projection spot size and line spacing with respect to the overall scan area. The system generated 2,000,000 sampled projection points over 1000 revolutions, while the camera recorded images at a resolution of $1,920 \times 1,080$ pixels (2,073,600 pixels per frame) and a frame rate of 240 fps. However, the projected image occupied only a portion of the camera frame due to the physical constraints of the experimental setup Camera sampling may therefore have limited the finest features distinguishable in the recorded projections.

Grayscale projection was demonstrated by applying Floyd–Steinberg dithering to input images before mapping them using sampled trajectories for binary laser modulation. An image comprising three distinct grayscale levels was first projected to demonstrate the representation of different apparent intensity levels through the spatial distribution of binary points (Fig. 1d). This approach was further demonstrated using an image of Marley the dog, in which variations in the distribution of illuminated points produced visually distinguishable tonal regions. In comparison, binary thresholding produced distinct illuminated and non-illuminated regions that preserved recognizable facial features but reproduced fewer fine image details (Fig. 3a). Dithering preserved more of the input image’s tonal variation, enabling more detailed image reproduction through binary laser modulation. Intermediate tones were represented without varying the intensity of individual points.

### *3.4 Alignment and continuous image projection across multiple fibers*

In the multi-fiber configurations ($1 \times 2$ and $2 \times 3$), the overlapping scanning areas varied in shape, orientation and spatial extent, as described previously. These differences were accounted for through scaling and spatial alignment of the individual fiber scanning regions. In the $1 \times 2$ configuration, the two scan regions were aligned horizontally to extend the projection area, as demonstrated using an asymmetrical reference image. Each fiber’s projection contribution occupied a distinct part of the image, including within the overlapping scan region. Following alignment, continuous images of the *Chrome Dinosaur and Cactus* were projected across two regions, with the image divided between the two (Fig. 5c).

In the $2 \times 3$ scanner configuration, the six scanning regions were aligned in both horizontal and vertical directions using the same asymmetrical reference pattern. Initial projections showed differences in the scale and spatial positioning of the reference image (Fig. 5b). The captured projection was then overlaid with the digital mapping of the reference image along each measured trajectory to reconstruct the spatial arrangement of the initial projection regions. Following scaling and alignment, the six reference regions were formed a tiled configuration (Fig. 5c). The combined tiled projection area was 92.3 $cm^2$, 4.3 times the mean area of the six initial projected reference images (21.4 $cm^2$), each representing the largest centered square within its respective scan field. The input image, “abcd 1234”, comprising cursive alphabets in the top row and numerical characters in the bottom row, was subsequently divided into six corresponding regions and scaled according to the aligned reference patterns. This produced a continuous image across the six scanning regions, with tiles meeting within the horizontal and vertical scan overlaps (Fig. 5d).

### *3.5 Multiplexed projection of complex grayscale images*

The projection of a more complex grayscale image was demonstrated using *Portable Cinema* (1977), an oil painting by distinguished Singaporean social realist painter Chua Mia Tee [26]. The original color image (Fig. 6a) was converted into a grayscale image and subsequently processed using Floyd–Steinberg dithering to generate binary point patterns. The resulting image was mapped onto the sampled trajectories and aligned across the six scanning regions for projection (Fig. 6b). Speed-dependent adjustment of the active points was applied to the *Portable Cinema* (1977) projection, visually reducing central brightness in each fiber projection and improving the apparent brightness across the six scanning regions. The projection reproduced the overall tonal composition of the original painting, with finer image details, such as the word “Tarzan” on a book, remaining discernible.

## 4. Discussion

Display and imaging systems have advanced rapidly, with growing demand for higher pixel counts across applications. However, multiplexing remains an actuator-dependent task that can increase system complexity. Building on previous work demonstrating 2D scanning with 1D actuation [9,10,15], this study extends fiber multiplexing both horizontally and vertically, from one layer of fibers to two layers, while retaining a single actuator, for projection. Although the fibers shared mechanical actuation, their scan fields differed in shape, orientation and size. These differences were taken into consideration for tiled projection. Each fiber’s trajectory was measured and used to map image data, with the scale and position of its assigned image region adjusted for tiling. Accounting for the timing difference between laser modulation and the onset of physical scanning reduced rotational misalignment, while measured-trajectory mapping reduced geometric distortion. Together, these steps enabled tiled projection across two- and six-fiber configurations without requiring identical scanning trajectories. This approach provides a basis for developing larger multi-layer and multi-column fiber-scanning systems with scalable projection coverage and total addressable points.

A multiplexable 2D optical scanner that does not require a separate actuator for each fiber has relevance across display and optical imaging architectures. The potential to scale scan size and the number of projected points using a single actuator is enticing and could support larger projection areas and greater sampling capacity. However, pixel count alone does not determine the amount of visual information resolved. In this study, projected regions across overlapping scan fields were tiled without repeating image content, providing a simplified approach to aligning image panes. Regions of overlap could also be scanned by multiple fibers to increase the number of projected samples in a region. Additionally, algorithms that identify boundaries for seamless stitching [27,28] could optimize tiling beyond matching horizontal borders. A single microcontroller can control multiple laser-modulation channels, enabling parallel projection across fibers. This approach to multiplexing channel count and projection size could be extended to larger fields of view. Measured fiber trajectories can inform image mapping before projection and reduce geometric distortion. Real-time updates would require integrating trajectory measurement with imaging or projection.

This proof-of-concept study has several limitations. In the current approach, improving the visual intensity uniformity of the projection by distributing the active points spatially reduced image detail toward the center. This reflects a trade-off in the temporally modulated binary projection scheme, where reducing the number of active points in a region also reduces the points available to represent fine detail there. Approaches such as varying the intensity of individual points could help improve intensity uniformity while retaining resolution.

Practical limitations in the current demonstration also include frame rate, which was not a primary focus and was kept low during this initial development. The low frame rate limits real-time viewing. Three approaches could increase the imaging rate: reducing the number of revolutions scanned per frame, increasing the resonant scanning frequency, and using the long fiber retrace duration for imaging. In this study, the retrace minimized residual oscillation before the start of a new scan, helping preserve image detail at the center. In future designs, the retrace which follows a different trajectory could either increase image fill or capture an additional image, while preserving continuity between frames.

Other practical considerations include replacing the monochromatic red lasers with red, green, and blue (RGB) configuration for color projection. The current benchtop setup also limits portability, and applications such as extended reality displays would require further miniaturization of the optical components, in particular the lens assembly and laser coupling optics. Finally, further multiplexing or higher scan frequencies may affect the consistency of parallel scans, making fiber length and clamping conditions important design parameters for scaling the architecture.

## 5. Conclusion

We demonstrated laser projection with multilayer fiber multiplexing on a single one-dimensional actuator, using six optical fibers arranged in two stacked layers of three on a piezoelectric bender. Individual trajectory mapping and spatial alignment enabled a composite projection covering 4.3 times the mean area of the largest centered squares within the individual scan fields. This shows that multilayer fiber arrays can expand projection coverage without additional actuators or identical fiber trajectories. Future work could investigate larger arrays, RGB illumination, miniaturized optics, and scan consistency at higher channel counts. Beyond projection, stacked arrays could extend earlier single-row shared-bender imaging [15] to cover a larger field of view in both horizontal and vertical directions.

Figure 1

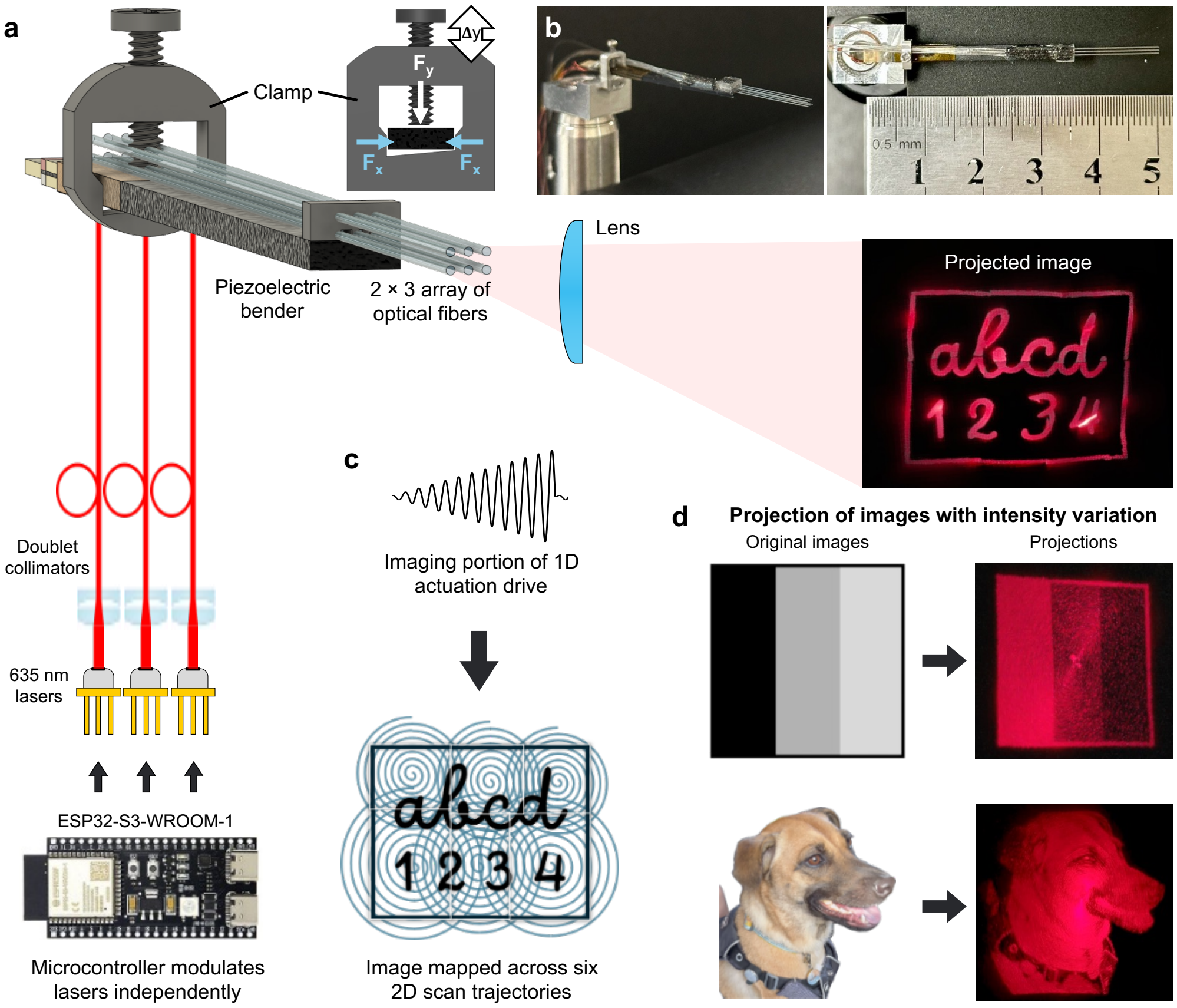

Fig. 1. Overview of the six-fiber scanning projection system. (a) An array of six optical fibers attached to a piezoelectric bender and held by a machined aluminum clamp. Vertical displacement of the screw, $\Delta y$, allowed adjustment of the clamping force, $F_y$, to tune scan circularity, with horizontal contact forces, $F_x$, acting on the bender. Three lasers were modulated in tandem with a microcontroller, coupled into single-mode optical fibers using doublet collimators. The tip of the scanning fibers was imaged in free space across a lens, projecting an image a distance away. (b) Six-fiber scanner mounted on a benchtop setup. (c) 2D spiral scan trajectories are generated by resonant fiber actuation using a 1D ramped sinusoidal actuation drive signal. The six fibers traced overlapping scan regions in a spiral fashion. Input images were aligned across overlapping regions and sampled along each fiber’s scan trajectory to form a continuous image comprising six distinct scan regions. (d) Original images (left) and their projections (right). The top row shows an image with three intensity levels—black, gray, and light gray—and its projection. The bottom row shows the photograph of Marley the dog and its projection, illustrating projection of images with grayscale variation using binary pixels with the system.

Figure 2

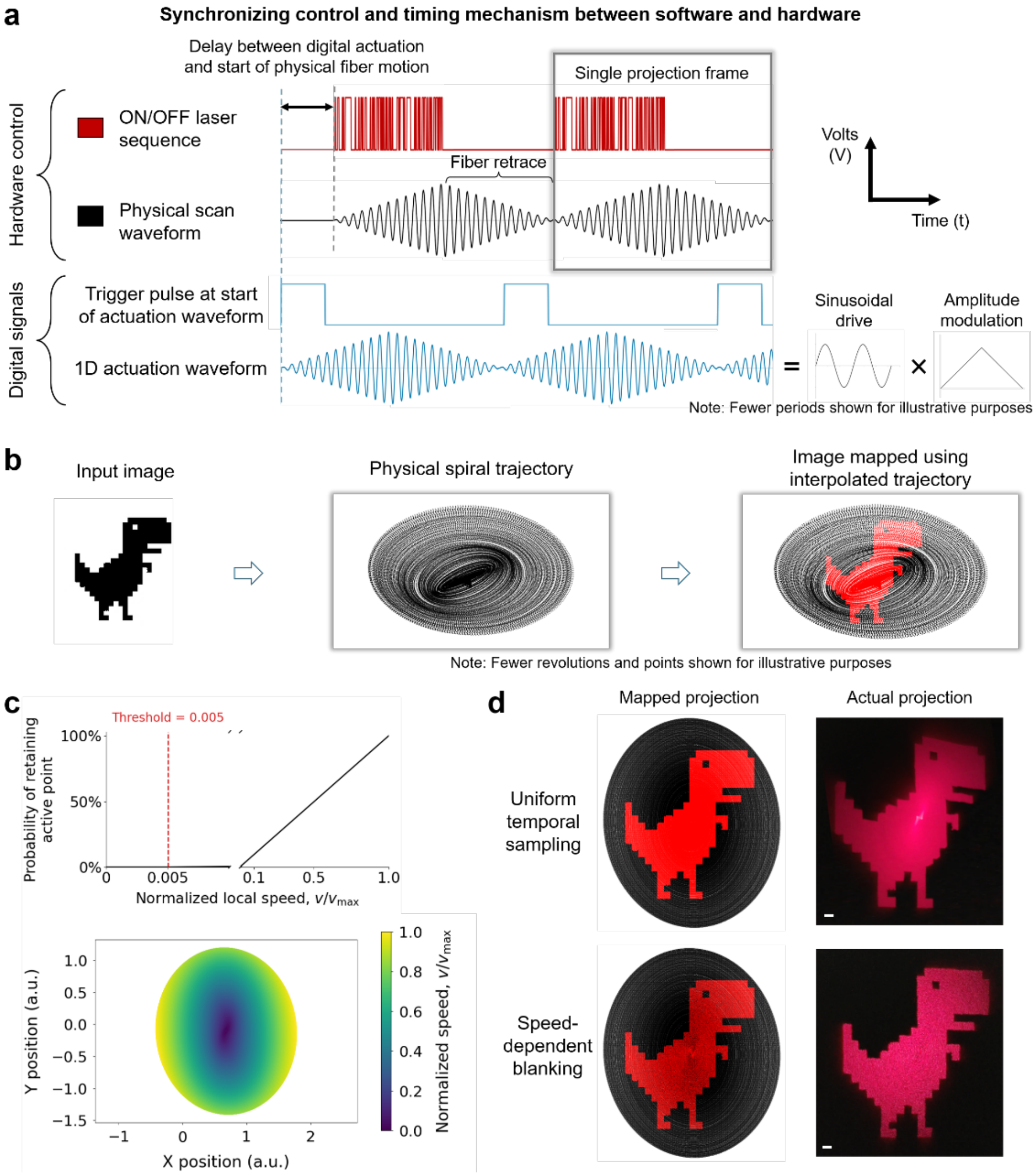

Fig. 2. Encoding and of binary images onto spiral scanning trajectories for projection. (a) Timing synchronization of the scanning fiber and laser modulation sequence. The input trigger was aligned with the start of the digital waveform, and the delay between the digital waveform and the onset of the physical spiral trajectory was accounted for in the laser modulation timing. (b) Grayscale input images were sampled with the interpolated physical spiral trajectory in a binary fashion, with number of revolutions and points per revolution defined. (c) Local scanning speeds were normalized to the maximum scanning speed, with active points at or below a normalized speed of 0.005 always blanked. Above this threshold, the probability of retaining an active point increased linearly with normalized scanning speed, reaching 100% at the maximum speed (top). The spatial distribution of normalized scanning speeds along the measured fiber trajectory is shown below, with lower speeds concentrated near the center of the scanning region. (d) Comparison of Chrome Dinosaur image projections using uniform temporal sampling (left) and speed-dependent blanking (right). The top row shows digital visualizations of the active projection points mapped onto the measured scanning trajectory, illustrating the reduction in active-point density in slower-scanning regions after blanking. The bottom row shows the corresponding camera-captured laser projections, demonstrating reduced central brightness artifacts and improved intensity uniformity following speed-dependent blanking.

Figure 3

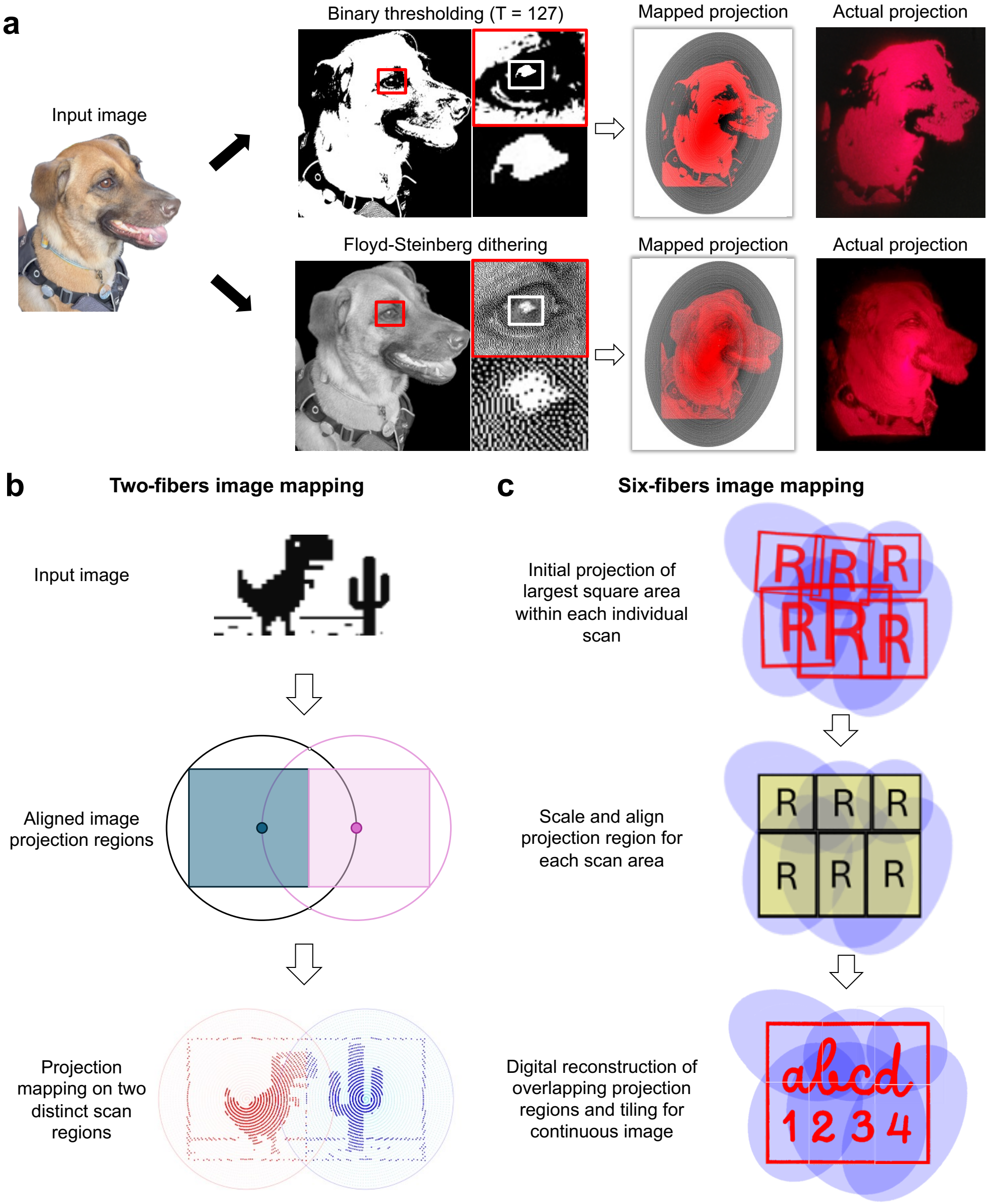

Fig. 3. (a) Projection of an image of Marley the dog following binary intensity thresholding ($T = 127$), showing distinct illuminated and non-illuminated regions with recognizable facial features (top). Projection of a grayscale image processed using Floyd–Steinberg dithering [23], showing tonal variations reproduced through the spatial distribution of binary laser points (bottom). (b) Method for mapping of imaging with two overlapping fibers. Identified projection regions are aligned, and non-overlapping images are mapped onto each defined region. (c) Mapping of a continuous image across six overlapping scan regions. An initial projection region was identified before scaling and alignment of the regions of each of the six fibers. Tiling method was employed for the eventual projection of an image continuous across the six scan regions.

Figure 4

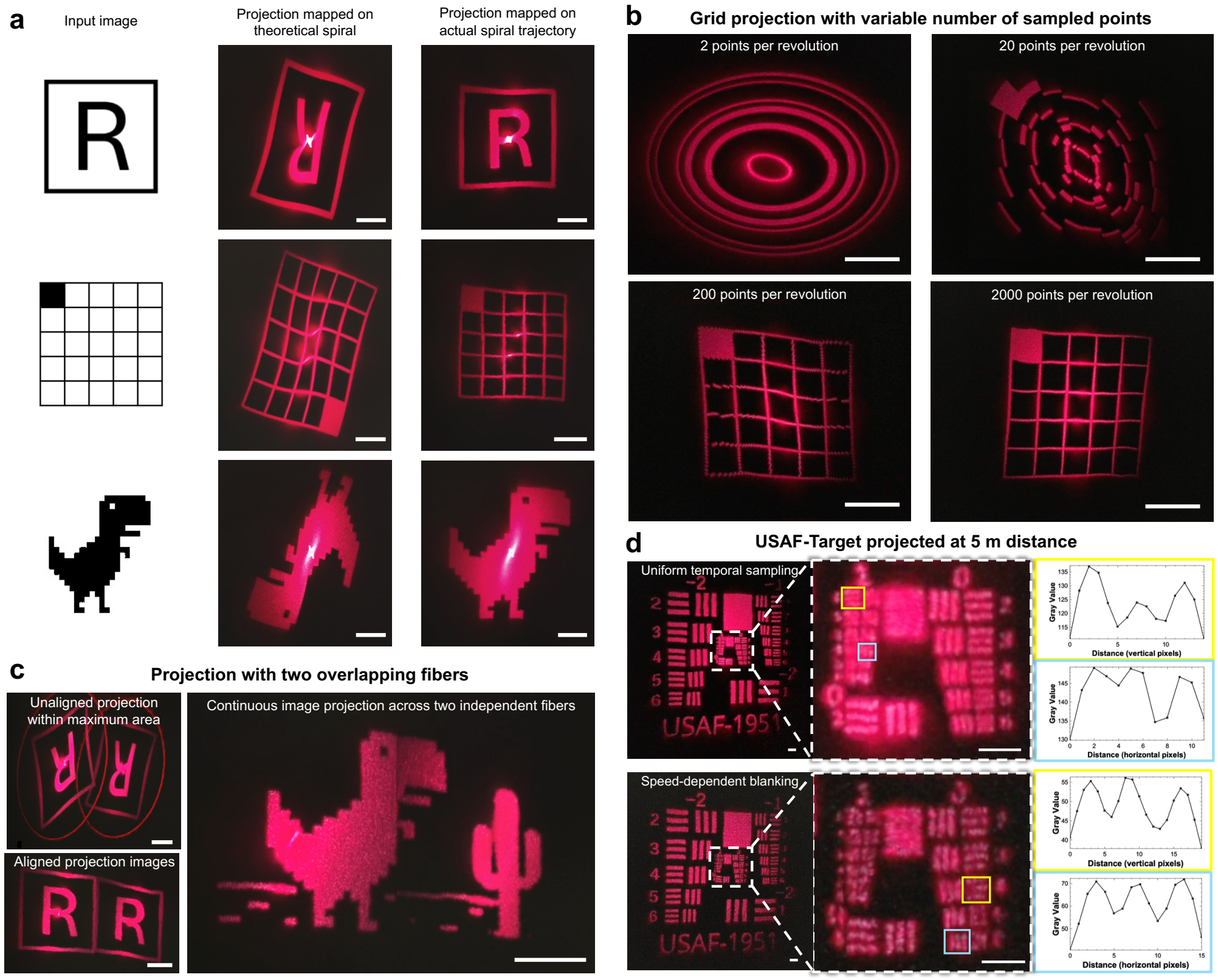

Fig. 4. Results for projection with one and two fibers. (a) Input images (left) were projected onto a theoretical spiral, assuming negligible timing alignment of the physical trace with actuation signal, which produced rotational artifacts and deformations in the projected image (middle). Mapping the projection to the sampled physical spiral trajectory mitigated image artifacts (right). (b) Increasing points within a projection area improved image detail, in 2000-line scans, from 2 to 2000 points per revolution. (c) Alignment and projection of a continuous image across two overlapping fiber scan regions. The panels show the unaligned theoretical projections and reference target within the maximum projection area, the aligned reference image across the two fields of view, and the continuous projection of *Chrome Dinosaur and Cactus* across both fields. (d) Projection of the USAF-1951 resolution target at a distance of 5 m from the rear of the imaging lens, using uniform temporal sampling (top) and speed-dependent blanking (bottom). The finest distinguishable line features, assessed using Sparrow's resolution criterion, were Group 1, Element 1 (horizontal) and Group 1, Element 4 (vertical) under uniform temporal sampling, and Group 0, Element 4 (horizontal) and Group 0, Element 6 (vertical) following speed-dependent blanking. All scale bars are 10 mm.

Figure 5

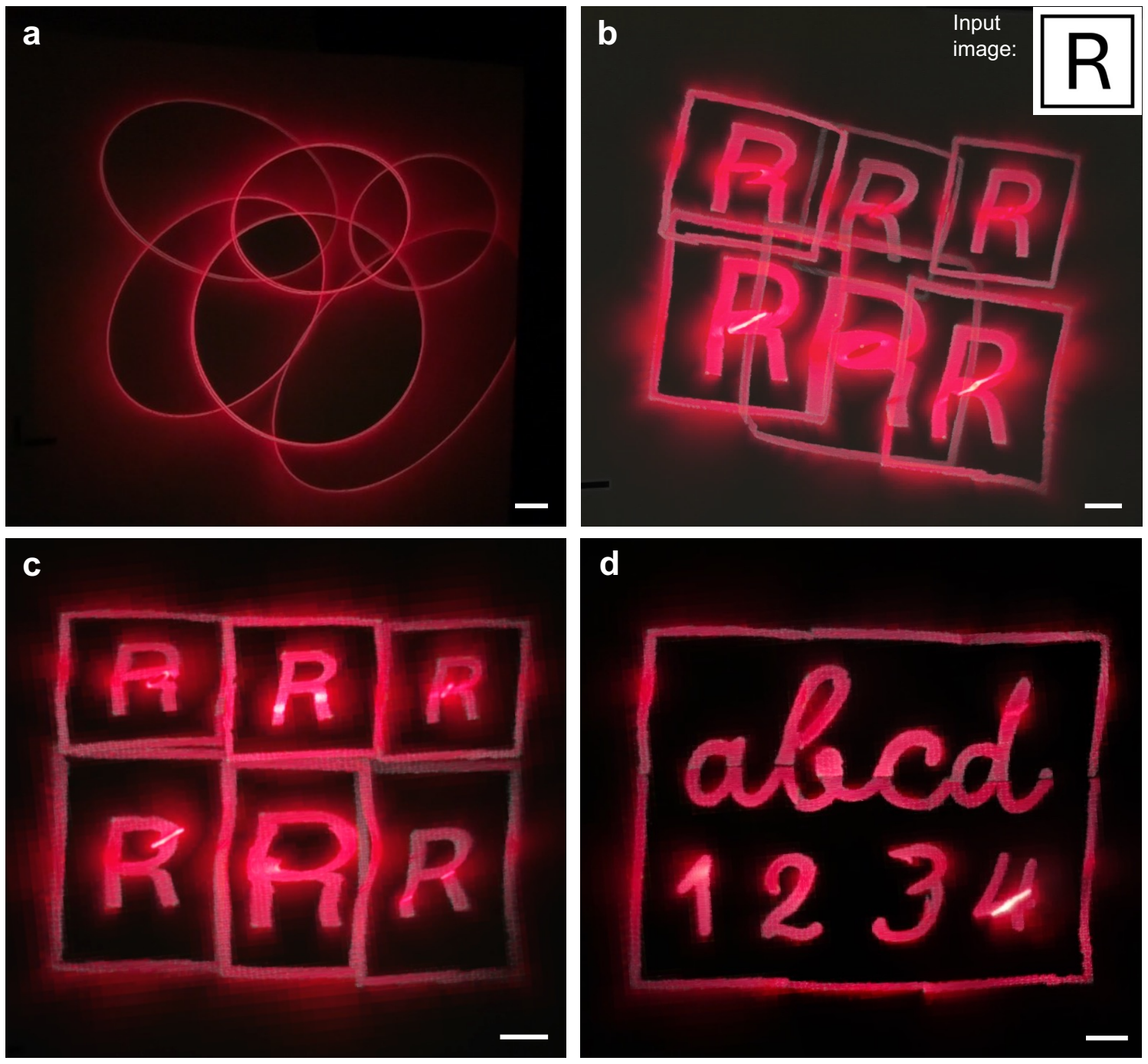

Fig. 5. Projection of a continuous image across six overlapping regions. (a) Boundaries and overlap of the six scan regions. (b) Initial projection of a non-symmetrical image centered within each projection region. (c) Tiled and scaled projections of the non-symmetrical image. (d) Resulting continuous image projected across the six independently scanned regions. All scale bars are 10 mm.

Figure 6

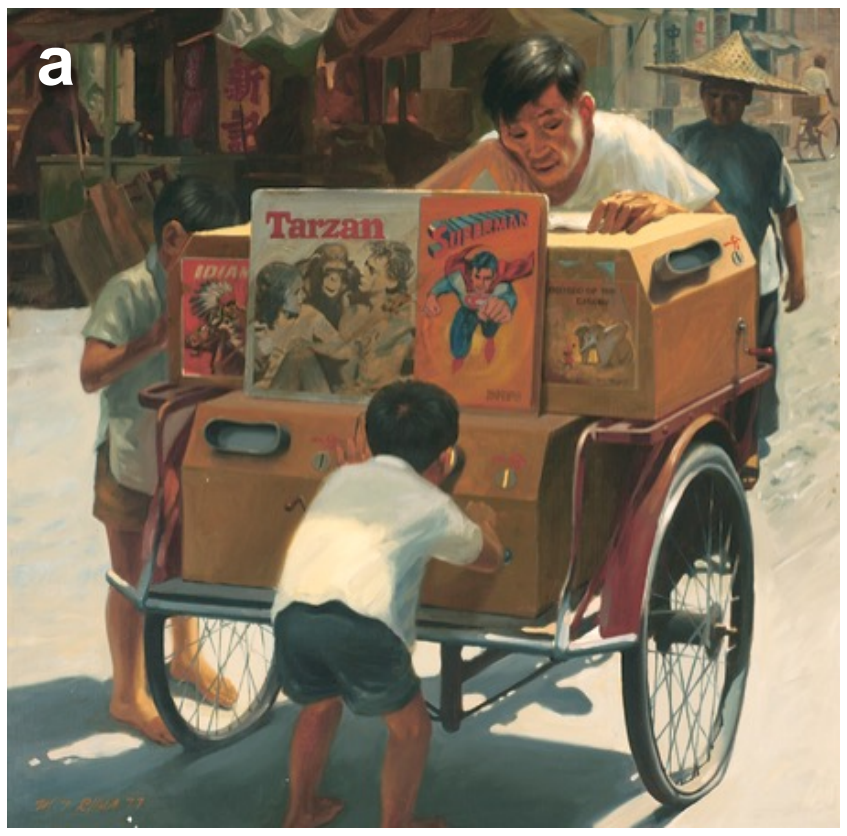

Chua Mia Tee

*Portable Cinema*

1977

Oil on canvas, 76.9 x 78.2 cm

Gift of Times Publishing Limited

Collection of National Gallery Singapore

Image courtesy of National Heritage Board, Singapore

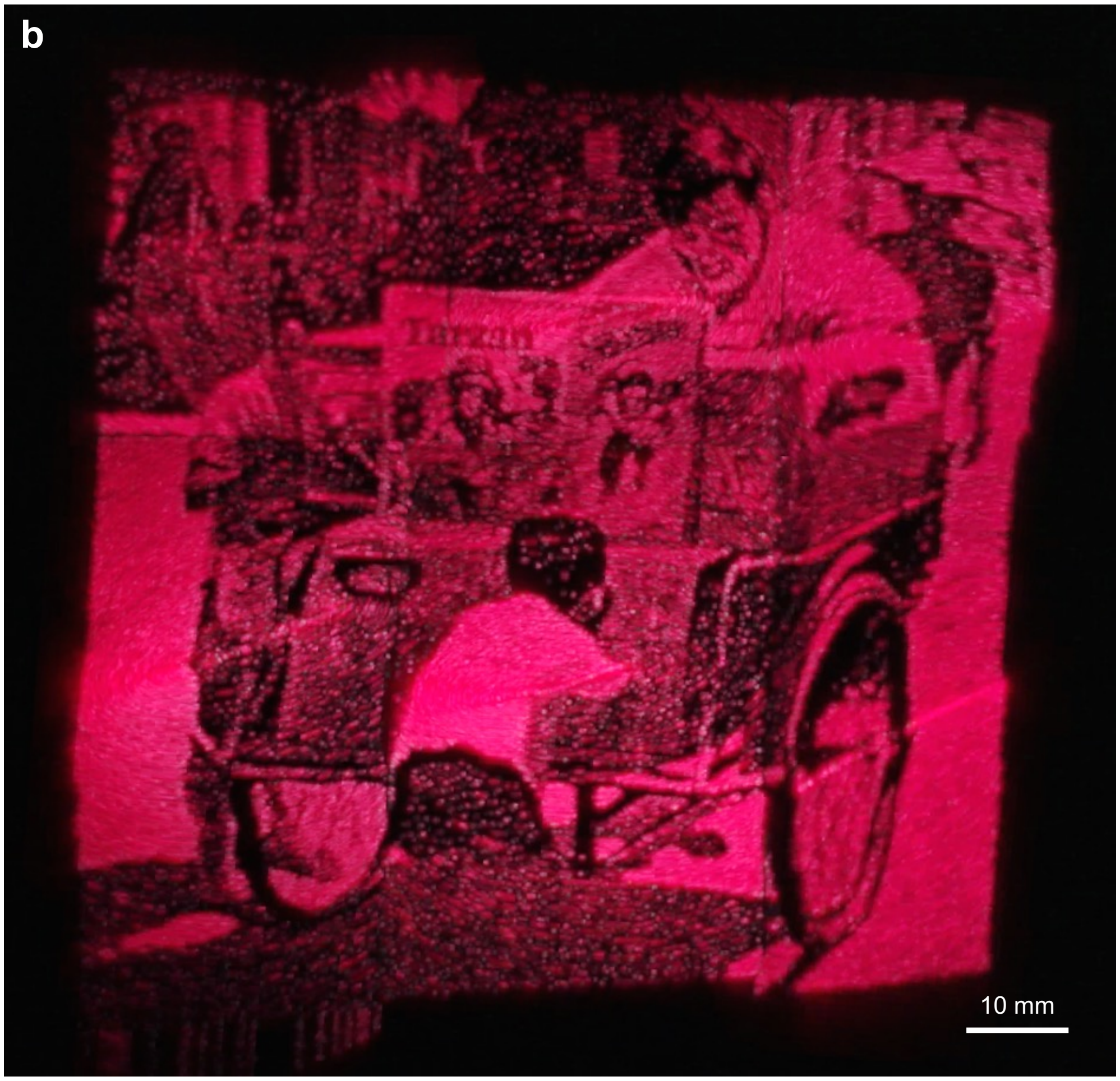

Fig. 6. (a) Original color image of the *Portable Cinema* (1977) oil on canvas painting by Chua Mia Tee. (b) Aligned projection of the dithered artwork across six fibers.